\documentclass[11pt,a4paper]{article}

\usepackage[T1]{fontenc}
\usepackage[utf8]{inputenc}
\usepackage{graphicx}
\usepackage{amsmath,amssymb}
\usepackage{booktabs}
\usepackage{siunitx}
\usepackage{cite}
\usepackage[colorlinks=true,linkcolor=blue,citecolor=blue,urlcolor=blue]{hyperref}
\usepackage{orcidlink}
\usepackage{xcolor}
\usepackage{QCDEX2026}

\begin{document}

\noindent\includegraphics[width=0.4\textwidth]{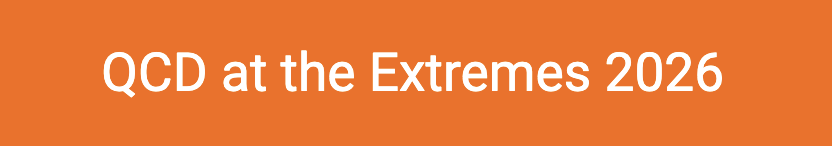}\par
\vspace{0.6em}
\begin{center}
  {\LARGE\bfseries Analyticity constraints on the charm spectral function from generalized moment sum rules: what new $R$ measurements can test\par}
  \vspace{0.8em}
  {\large
    Arnau Beltran$^{1,2,3}$\orcidlink{0000-0000-0000-0000}
    \quad Pere Masjuan$^{4}$\orcidlink{0000-0000-0000-0000}
    \quad and\quad Antonio Rivera$^{4,*}$\orcidlink{0000-0000-0000-0000}\par}
  \vspace{0.5em}
  {\small
    $^{1}$PRISMA$^{++}$ Cluster of Excellence and Institut f\"ur Kernphysik, Johannes Gutenberg-Universit\"at Mainz, 55099 Mainz, Germany\par
    $^{2}$Instituto de F\'isica Te\'orica UAM-CSIC, c/ Nicol\'as Cabrera 13-15, Universidad Aut\'onoma de Madrid, Cantoblanco E-28049 Madrid, Spain\par
    $^{3}$Dpto.\ de F\'isica Te\'orica, Universidad Aut\'onoma de Madrid, Cantoblanco E-28049 Madrid, Spain\par
    $^{4}$Grup de F\'isica Te\`orica, Departament de F\'isica, Universitat Aut\`onoma de Barcelona, and Institut de F\'isica d'Altes Energies (IFAE), The Barcelona Institute of Science and Technology, Campus UAB, 08193 Bellaterra (Barcelona), Spain\par}
  \vspace{0.35em}
  {\small $^{*}$Corresponding author: \href{mailto:arivera@ifae.es}{arivera@ifae.es}\par}
  \vspace{0.35em}
  {\small\itshape refereed by the conveners of QCDEX2026\par}
\end{center}
\vspace{0.5em}

\begin{abstract}
A local change of the charm spectral function changes every moment of the charm vector correlator, each with its own weight. In relativistic QCD moment sum rules, analyticity requires a single hadronic description to reproduce all moments at once, and with them any kernel analytic along the cut. The consistency across moments thus constrains both how much spectral strength lies in each energy range and where. We use this to examine what perturbative QCD, lattice QCD and $e^+e^-$ data tell us about the charm spectral function. Our perturbative moments, which set both the strength that the spectral function must carry and the resolution with which the sum rules see it, agree with the lattice moments. The moments derived from data lie below both, by about $3\sigma$ for the first and the zeroth moments, and the difference decreases with the order of the moment. A naive estimate with the recent charm-tagged BESIII data, which need no light-quark subtraction, brings the moments from data closer but leaves this pattern in place. We therefore perform a sensitivity analysis of the spectral function to understand which spectral discrepancies account for the differences between the moments from these approaches, including the zeroth moment, which has no lattice counterpart. The pattern points to the open-charm range below $4.8$~GeV, which the BESIII data measure with high precision, so consistency across moments and the measured strength pull in different directions. We identify what new measurements can test.
\end{abstract}

\noindent\textbf{Keywords:} QCD sum rules; charm spectral function; lattice QCD; muon $g-2$; hadronic vacuum polarization

\section{Introduction}

The moments of the charm vector correlator are weighted integrals of the charm spectral function $R_c(s)$, with weights that fall as powers of $s$. A change of $R_c$ in a limited energy range therefore changes every moment, each by an amount set by its weight, and the pattern across moments carries information on where the change lies. The moments have been determined in perturbative QCD~\cite{Chetyrkin:2006xg,Boughezal:2006px,Maier:2008he,Maier:2009fz,Kiyo:2009gb}, in lattice QCD~\cite{HPQCD:2008kxl,Nakayama:2016atf,Hatton:2020qhk} and from $e^+e^-$ data~\cite{Erler:2016atg,Kuhn:2007vp,Dehnadi:2011gc}. With new measurements of $R$ above the charm threshold~\cite{BESIII:2026pgr,TalkKharlamova}, a question raised at this workshop is what each of them can test.

Relativistic QCD moment sum rules~\cite{Novikov:1977dq,Shifman:1978bx,Erler:2002bu,Erler:2016atg,Erler:2022mzd} equate moments computed in perturbative QCD, in the Euclidean region, to the same moments of a hadronic description of $R_c$. Analyticity requires this equality for every moment at once, and with them for every kernel analytic along the cut. In Ref.~\cite{Beltran:2026qgu} we used this generalization to include the kernel of an observable in the sum rules, and determined the charm and bottom masses together with their contributions to the hadronic vacuum polarization (HVP) of the muon $g-2$~\cite{Muong-2:2026qnz,Aliberti:2025beg}, with their correlation (summary in Ref.~\cite{Rivera:2026phipsi}). Since all parameters and observables follow from the same equations, the sum rules determine them together with their correlations. This consistency was not automatic. It required placing the $\psi(3770)$ and $\psi(4040)$ explicitly, and it fixed the spectral function above the data without matching to perturbative QCD at a chosen energy~\cite{Beltran:2026qgu}. Here we use the same consistency condition as a probe of the charm spectral function, and confront it with lattice QCD and with data.

We state the consistency condition and what it can resolve (Sect.~\ref{sec:method}), check its QCD side with lattice QCD (Sect.~\ref{sec:lattice}), compare it with the moments from data (Sect.~\ref{sec:exp}), find which changes of the spectral function account for the difference (Sect.~\ref{sec:sens}), and identify the measurements that can test them (Sect.~\ref{sec:tests}).

\section{Consistency of the sum rules as a constraint on the spectral function}
\label{sec:method}

For a kernel $K(s)$ analytic along the cut, the generalized sum rules of Ref.~\cite{Beltran:2026qgu} equate two determinations of the same weighted integral,
\begin{equation}
\mathcal A_n^{\rm QCD}[K]=\mathcal A_n^{\rm had}[K]\equiv\int_{4\hat m_c^2}^\infty \frac{ds}{s^{n+1}}\,K(s)\,\big[R_c^{\rm res}(s)+R_c^{\rm cont}(s)\big]\,.
\label{eq:sumrule}
\end{equation}
The left-hand side, which we call the QCD side, is computed in perturbative QCD to $\mathcal O(\alpha_s^3)$~\cite{Kiyo:2009gb,Greynat:2011zp,Beltran:2026qgu}. The right-hand side, which we call the hadronic side, describes $R_c$ by the narrow resonances,
\begin{equation}
R_c^{\rm res}(s)=\sum_R\frac{9\pi M_R\Gamma^e_R}{\alpha^2(M_R)}\,\delta(s-M_R^2)\,,
\label{eq:res}
\end{equation}
entered through their measured electronic widths~\cite{ParticleDataGroup:2026aaa}, and by the continuum, the non-resonant part above the open-charm threshold, given by its perturbative form with one free shape parameter, $\lambda_3$~\cite{Beltran:2026qgu}. For $K=1$, Eq.~(\ref{eq:sumrule}) gives the ordinary moments $\mathcal M_n$, and for the QED kernel $\hat K^{(2)}$~\cite{Krause:1996rf} it gives $a_\mu^{\rm HVP,LO}(c)=(\alpha m_\mu/3\pi)^2\,\mathcal A_1[\hat K^{(2)}]$. Two sum rules, one of them for the zeroth moment, fix $\hat m_c$ and $\lambda_3$, and every other moment and kernel is then a test of the same hadronic side. In Ref.~\cite{Beltran:2026qgu} this gave $\hat m_c(\hat m_c)=1265.1(8.4)$~MeV and $a_\mu^{\rm HVP,LO}(c)=14.50(14)\times10^{-10}$.

\paragraph{Consistency across kernels.}
Equation~(\ref{eq:sumrule}) holds for each kernel, but the kernels are not independent. By Cauchy's theorem, a weighted integral of $R_c$ along the cut equals the vacuum polarization evaluated where the weight is singular. The ordinary moments probe it at zero momentum. The HVP kernel is singular along the spacelike axis, but its discontinuity is concentrated at momenta of order $m_\mu$, where $m_\mu^2/4\hat m_c^2\approx10^{-3}$ and the vacuum polarization is still given by its Taylor coefficients, the moments. The remainder, suppressed by this ratio, gives logarithmic moments with finite perturbative coefficients~\cite{Beltran:2026qgu}. Consistency across moments is therefore consistency across kernels, a constraint from analyticity on the hadronic side that goes beyond a single sum rule.

\paragraph{The zeroth moment.}
The zeroth moment is defined from the ultraviolet limit of the correlator, after subtracting its asymptotic behaviour~\cite{Erler:2002bu,Erler:2016atg}. Its weight, $1/s$, falls most slowly, so it is the moment most sensitive to the continuum, while it depends little on the mass~\cite{Erler:2016atg}. Strength added between $4.8$ and $7$~GeV changes $\mathcal M_0$ about three times more than $\mathcal M_1$, in relative terms (Sect.~\ref{sec:sens}). The zeroth moment thus fixes how much strength there is, and the higher moments test where it lies. Including it breaks the near-degeneracy between the mass and $\lambda_3$ that persists with higher moments alone, so that both are determined together with their correlation~\cite{Beltran:2026qgu}. The same holds for any observable computed from the same hadronic side. For $a_\mu^{\rm HVP,LO}(c)$, the correlation with the mass is $-0.68$, and it reduces the uncertainty by $30\%$ to $57\%$ with respect to data-driven evaluations~\cite{Beltran:2026qgu}.

\paragraph{Global duality does not make the sum rules blind to local structure.}
Each part of the spectrum enters $\mathcal M_n$ with the weight $s^{-(n+1)}$. A given strength placed at $\sqrt s=4.5$~GeV instead of at the $J/\psi$ mass contributes $0.47$, $0.22$, $0.11$, $0.05$ and $0.02$ times as much to $\mathcal M_0$ to $\mathcal M_4$. In our description, the $J/\psi$ and $\psi(2S)$ give $54\%$ to $92\%$ of $\mathcal M_1$ to $\mathcal M_4$, the open-charm range from $2M_D$ to $4.8$~GeV $19\%$ to $7\%$, and the region above $27\%$ to $1\%$. Across a narrow range the weight varies slowly, so a moment sees the strength of the range as if it sat at one point, its mean position. How it is distributed around that point enters only at second order, at the level of $1\%$ to $2\%$ of each moment in the open-charm range, comparable to the truncation error of the perturbative side. The sum rules therefore resolve the strength in each range and its mean position. A resonance, as seen by the moments, is its strength at its position, which is why the $\psi(3770)$ and $\psi(4040)$ can also enter through Eq.~(\ref{eq:res}). Placing them explicitly removes a drift of the mass with the moment pair, and with the mass corrections in the continuum the masses from the pairs $(0,n)$ agree within about $1$~MeV up to $(0,4)$~\cite{Beltran:2026qgu}.

The QCD side of Eq.~(\ref{eq:sumrule}) can be tested without any data. We do this first, with lattice QCD.

\section{The QCD side checked with lattice QCD}
\label{sec:lattice}

The time moments of the charm vector correlator computed by HPQCD give $\mathcal M_1$ to $\mathcal M_4$ through Eq.~(36) of Ref.~\cite{Hatton:2020qhk}, from connected correlators, which matches the non-singlet quantity our perturbative moments refer to~\cite{Kiyo:2009gb}. They are independent determinations of the left-hand side of our sum rules, the QCD side. However, there is no lattice counterpart of the zeroth moment.

\begin{table}[t]
\centering
\caption{Charm moments $10^n\mathcal M_n$ (in GeV$^{-2n}$). The QCD side is given by perturbative QCD at $\hat m_c(\hat m_c)=1265.1$~MeV~\cite{Beltran:2026qgu}, and by the lattice moments of Table XIII of Ref.~\cite{Hatton:2020qhk}, converted with their Eq.~(36). The hadronic side, Eq.~(\ref{eq:sumrule}) with $K=1$, is given by ours, with the continuum fixed by the pair $(0,3)$~\cite{Beltran:2026qgu}, and by the moments from data of Sect.~\ref{sec:exp}. In the last two rows, QCD refers to the lattice moments and to our perturbative $\mathcal M_0$.}
\label{tab:moments}
\renewcommand{\arraystretch}{1.12}
\setlength{\tabcolsep}{4pt}
\sisetup{uncertainty-mode=compact,table-align-uncertainty=true}
\begin{tabular}{l S[table-format=-1.3(2)] S[table-format=1.4(2)] S[table-format=1.4(2)] S[table-format=1.4(2)] S[table-format=1.4(3)]}
\toprule
 & {$n=0$} & {$n=1$} & {$n=2$} & {$n=3$} & {$n=4$}\\
\midrule
perturbative QCD & -1.999(12) & 2.192(23) & 1.522(30) & 1.330(44) & 1.249(69)\\
lattice & {} & 2.2061(68) & 1.5219(76) & 1.3379(88) & 1.2712(101)\\
\midrule
sum-rule hadronic side & -1.999(12) & 2.194(15) & 1.525(17) & 1.330(18) & 1.258(19)\\
from data & -2.171(57) & 2.109(29) & 1.475(22) & 1.298(21) & 1.238(20)\\
\quad QCD$/$data $-1$ (\%) & 7.9 & 4.6 & 3.2 & 3.1 & 2.7\\
\quad in units of $\sigma$ & 3.0 & 3.2 & 2.0 & 1.8 & 1.5\\
\bottomrule
\end{tabular}
\end{table}

\begin{figure}[!t]
  \centering
  \includegraphics[width=0.9\textwidth]{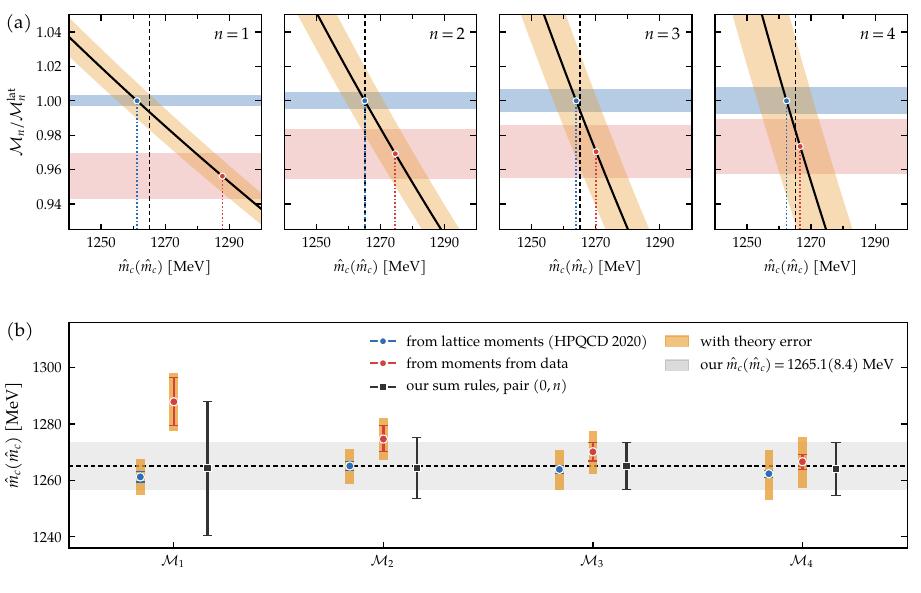}
  \caption{(a) Moments normalized to the lattice value against $\hat m_c(\hat m_c)$, with our perturbative prediction (black) and its theory error (orange), the lattice moments (blue) and the moments from data (red). Each crossing gives the mass shown in (b). (b) For each reference moment, the mass at which our perturbative moment equals it. Colored bars show the uncertainty of the reference moment, and orange bars its combination with the theory error. Black squares show our determinations from the pairs $(0,n)$ with their total uncertainty, and the gray band $\hat m_c(\hat m_c)=1265.1(8.4)$~MeV~\cite{Beltran:2026qgu}.}
  \label{fig:masses}
\end{figure}

Table~\ref{tab:moments} compares our perturbative moments, at our mass, with the lattice moments. We include our truncation error, estimated from the largest group-theory factor of the next order in the same way for every moment~\cite{Erler:2016atg}, as well as the uncertainties of $\alpha_s$, the gluon condensate and the perturbative coefficients~\cite{Beltran:2026qgu}. The moments differ by $0.7\%$ or less for $\mathcal M_1$ to $\mathcal M_3$ and by $1.7\%$ for $\mathcal M_4$, that is $0.6\sigma$, $0.0\sigma$, $0.2\sigma$ and $0.3\sigma$. Each lattice moment, equated to our perturbative moment, also gives a charm mass (Fig.~\ref{fig:masses}). The four lattice masses lie between $1261.2$ and $1265.1$~MeV, consistent with ours, and our $a_\mu^{\rm HVP,LO}(c)$ agrees with the HPQCD value $14.638(47)\times10^{-10}$~\cite{Hatton:2020qhk} within $1\sigma$. The two determinations are complementary. The lattice gives $\mathcal M_1$ to $\mathcal M_4$ of the connected correlator independently of perturbation theory. The sum rules add the zeroth moment, the correlations between the quantities they determine, and the connection of all moments to the physical spectral function and to observables such as $a_\mu$.

This check does not need the hadronic spectral function. Any difference with the data therefore concerns the spectral function, and we now obtain the moments from data in the same framework.

\section{Moments from data}
\label{sec:exp}

The moments from data use the same ingredients as our hadronic side, Eq.~(\ref{eq:sumrule}) with $K=1$, with data in place of the continuum where data exist. The $J/\psi$ and $\psi(2S)$ enter through Eq.~(\ref{eq:res}). Between $2M_D$ and $4.8$~GeV we use the inclusive data after subtracting the light-quark part with perturbative QCD~\cite{Beltran:2026qgu}, whose moments are given in Table 8 of Ref.~\cite{Erler:2016atg}. Above $4.8$~GeV, where data are scarce, we use our continuum with $\lambda_3$ fixed by the zeroth moment of these data~\cite{Beltran:2026qgu}.

The moments from data lie below both QCD determinations (Table~\ref{tab:moments}), most for $\mathcal M_0$ and $\mathcal M_1$, by about $3\sigma$, and less for the higher moments. Accordingly, the mass that each of them gives decreases with $n$ (Fig.~\ref{fig:masses}(b)), while the lattice moments give essentially one mass. They agree within $0.6\%$ with the moments of Ref.~\cite{Dehnadi:2011gc}, obtained with data up to $10.5$~GeV.

Our sum-rule hadronic side, in contrast, satisfies the QCD side for $\mathcal M_0$ and $\mathcal M_3$ by construction. In Ref.~\cite{Beltran:2026qgu}, consistency across moments requires a continuum that exceeds the data between $2M_D$ and $4.8$~GeV by about $15\%$ of their zeroth moment~\cite{Beltran:2026qgu,Rivera:2026phipsi}. This hadronic side, with no lattice input, reproduces the lattice $\mathcal M_1$, $\mathcal M_2$ and $\mathcal M_4$ within $1\%$ (Table~\ref{tab:moments}). The difference from the data enters our calibration error, which decreases from $8.0$~MeV for the pair $(0,2)$ to $3.4$~MeV for $(0,3)$, included in our $8.4$~MeV~\cite{Beltran:2026qgu}.

\paragraph{Charm-tagged BESIII data.}
The light-quark part subtracted between $2M_D$ and $4.8$~GeV has a normalization of $1.02\pm0.01$ relative to perturbative QCD, fitted below threshold, and a $2\%$ change lowers the zeroth moment of this range by $3.4\%$~\cite{Erler:2016atg}. The inclusive $R$ measurements below threshold show tensions with perturbative QCD~\cite{Boito:2025qfz,Kataev:2026gea}. BESIII have measured $e^+e^-\to D^0/D^+/D_s^++X$ at 150 energies between $3.81$ and $4.95$~GeV, with a typical systematic uncertainty of $2.4\%$~\cite{BESIII:2026pgr}. A charmed meson is reconstructed in every event, so no light-quark subtraction is needed. With the $\psi(3770)$ added through its electronic width, these data give $0.642(17)$ for the zeroth moment of the range, against $0.637(20)$ from the earlier data~\cite{Erler:2016atg}. They bring the moments from data closer to the QCD values, by $0.3\%$ or less, and leave the pattern in place.

Consistency across moments and the measured strength thus lead to different moments. Since each part of the spectrum enters each moment with a known weight, the pattern of the difference across moments tells where they pull apart.

\section{Where consistency and data differ}
\label{sec:sens}

We perform a sensitivity analysis of the spectral function to understand which spectral discrepancies account for the difference between the moments from data and the QCD values, which Fig.~\ref{fig:masses} shows as different masses, more so for lower $n$. We do not reconstruct the spectral function, but ask which modifications, in which energy region, are compatible with the whole set of moments. Table~\ref{tab:sens} gives the change of each moment under simple modifications, and its last row the difference.

\begin{table}[t]
\centering
\caption{Change of the moments from data, in \% of their value, when an electronic width is multiplied by $1.01$, when $R_c$ is multiplied by $1.1$ in the stated range, or when our continuum above $4.8$~GeV is replaced by the perturbative $R_c$. The last column gives the ratio of the changes of $\mathcal M_0$ and $\mathcal M_1$, which does not depend on the size of a change. The last row gives the difference between the QCD values and the moments from data (Table~\ref{tab:moments}).}
\label{tab:sens}
\renewcommand{\arraystretch}{1.12}
\setlength{\tabcolsep}{4pt}
\begin{tabular}{l S[table-format=2.2] S[table-format=1.2] S[table-format=1.2] S[table-format=1.2] S[table-format=1.2] S[table-format=1.2]}
\toprule
change & {$\mathcal M_0$} & {$\mathcal M_1$} & {$\mathcal M_2$} & {$\mathcal M_3$} & {$\mathcal M_4$} & {$\mathcal M_0/\mathcal M_1$}\\
\midrule
$\Gamma^e(J/\psi)$, $+1\%$ & 0.42 & 0.45 & 0.67 & 0.79 & 0.86 & 0.93\\
$\Gamma^e(\psi(2S))$, $+1\%$ & 0.15 & 0.11 & 0.12 & 0.10 & 0.08 & 1.32\\
$R_c$ from $2M_D$ to $4.8$~GeV, $+10\%$ & 2.93 & 1.66 & 1.33 & 0.86 & 0.52 & 1.77\\
$R_c$ from $4.8$ to $7$~GeV, $+10\%$ & 4.55 & 1.42 & 0.64 & 0.24 & 0.09 & 3.21\\
$R_c$ from $7$ to $11.2$~GeV, $+10\%$ & 5.97 & 0.81 & 0.16 & 0.03 & 0.00 & 7.36\\
perturbative $R_c$ above $4.8$~GeV & 13.23 & 3.27 & 1.42 & 0.54 & 0.20 & 4.05\\
\midrule
QCD$/$data $-1$ & {$7.9(2.7)$} & {$4.6(1.4)$} & {$3.2(1.6)$} & {$3.1(1.7)$} & {$2.7(1.8)$} & {$1.73(27)$}\\
\bottomrule
\end{tabular}
\end{table}

The changes are linear in $R_c$, so the ratio of the changes of $\mathcal M_0$ and $\mathcal M_1$ does not depend on the size of a modification, only on where it acts. For strength added in a range, it is proportional to the average energy at which it is added. The difference between the QCD values and the moments from data gives $1.73(27)$. A change between $2M_D$ and $4.8$~GeV, with $1.77$, reproduces this pattern across all five moments. A change of the $J/\psi$ width, whose effect grows with $n$, or of $R_c$ above $4.8$~GeV, which changes $\mathcal M_0$ much more than $\mathcal M_1$, does not. Moving strength within a range at fixed amount leaves $\mathcal M_0$ unchanged and cannot account for its difference.

This distinction requires the zeroth moment. With $\mathcal M_1$ to $\mathcal M_4$ alone, a change between $2M_D$ and $4.8$~GeV and one between $4.8$ and $7$~GeV reproduce the difference equally well. Replacing our continuum above $4.8$~GeV by the perturbative $R_c$, as in Ref.~\cite{Kuhn:2007vp}, brings $\mathcal M_1$ to $\mathcal M_4$ within $1.3\%$ to $2.5\%$ of the lattice moments and within $0.7\%$ of the moments of Ref.~\cite{Kuhn:2007vp}, but $\mathcal M_0$ then exceeds our perturbative value by $6.1\%$. The consistency across all moments, including $\mathcal M_0$, tells these modifications apart.

The modification compatible with the moments lies in the range where the data are most precise, and the charm-tagged BESIII data confirm them within $1\%$. In Ref.~\cite{Beltran:2026qgu}, the consistency across moments, with no lattice input, pointed the same way, with about $15\%$ more strength in this range than the data show. Analyticity, through the consistency across moments, and the measured strength thus pull in different directions, and the moments tell where.

\section{What new measurements can test}
\label{sec:tests}

Each change in Table~\ref{tab:sens} corresponds to a quantity that can be measured, and each measurement tests a different part of the constraint from analyticity.
\begin{enumerate}
\item \textbf{The $J/\psi$ electronic width at the $1\%$ level.} It enters every moment and dominates the higher ones, so it fixes the resonant part of every sum rule, and its precision limits how well the moments isolate the non-resonant spectrum. It is also where lattice QCD and experiment meet directly. The experimental average is $5.53(10)$~keV~\cite{ParticleDataGroup:2026aaa}, and the lattice value, $5.637(47)(13)$~keV~\cite{Hatton:2020qhk}, lies about one standard deviation above it.
\item \textbf{The open-charm cross section from threshold to $5$~GeV, with its covariance and the charmed-baryon and hidden-charm final states.} This is where consistency across moments and the data pull apart. A measurement of $R_c$ there tests directly whether the measured spectral function satisfies the sum rules, that is, whether quark-hadron duality holds on average across the threshold region, as every sum-rule determination assumes. The charm-tagged BESIII data~\cite{BESIII:2026pgr} measure it without a light-quark subtraction, both its strength and its mean position.
\item \textbf{The inclusive $R$ between $4.6$ and $11$~GeV.} Data-driven evaluations switch to perturbative QCD in this range, at different energies, and their values of $a_\mu^{\rm HVP,LO}(c)$ differ above $4.8$~GeV~\cite{Beltran:2026qgu}. Our continuum and the perturbative $R_c$ differ there by up to $18\%$, which the higher moments cannot resolve and $\mathcal M_0$ weights most. KEDR has performed a scan between $4.56$ and $6.96$~GeV~\cite{TalkKharlamova}. With correlated and uncorrelated uncertainties given separately, such data would replace the matching by measurement where $\mathcal M_0$ is most sensitive.
\end{enumerate}

\section{Conclusions}

A local change of the charm spectral function is seen by every moment, each with its own weight, and analyticity requires one hadronic description to satisfy all of them, together with every kernel analytic along the cut. In generalized moment sum rules this consistency condition constrains how much strength lies in each energy range and where, and it determines the parameters and observables together with their correlations. The correlated determination of the charm mass and its HVP contribution in Ref.~\cite{Beltran:2026qgu} is one application. Our perturbative QCD side agrees with the lattice moments of HPQCD without the need for the hadronic spectral function. The lattice gives $\mathcal M_1$ to $\mathcal M_4$ with high precision, and the sum rules add the zeroth moment, the correlations and the connection to the physical spectral function and to observables. The moments from data lie below both QCD determinations, by $4.6\%$ to $2.7\%$ for $\mathcal M_1$ to $\mathcal M_4$ and by $7.9\%$ for $\mathcal M_0$. A sensitivity analysis shows that, of simple modifications of the spectral function, only one between $2M_D$ and $4.8$~GeV reproduces this pattern, in the range that the charm-tagged BESIII data measure precisely.

Two conclusions follow. First, the lattice moments and the moments from $R$ data cannot be compared meaningfully without the zeroth moment. The first to fourth moments alone cannot tell a change near threshold from one above $4.8$~GeV, and $\mathcal M_0$, which has no lattice counterpart, is what separates them. Second, with $\mathcal M_0$ included, together with the correlations between all parameters and the kernel of the observable in the sum rules, the moments show a tension between consistency across moments and the measured strength, at the level of about $3\sigma$ in $\mathcal M_0$ and $\mathcal M_1$, but not enough to conclude that either has a problem. With present data this tension remains inconclusive, and settling it requires more precise data, in particular for the $J/\psi$ electronic width, the open-charm cross section with its covariance and the inclusive $R$ up to $11$~GeV. We look forward to future BESIII and KEDR results.

\section*{Acknowledgements}
We thank the organizers of QCD@Extremes 2026, A.~L.~Kataev for the question that motivated this contribution and for discussions, and D.~Boito and M.~Caram for discussions. This work is supported by grant PID2024-160152NB-I00 funded by MICIU/\allowbreak AEI/\allowbreak 10.13039/\allowbreak 501100011033 and by ``ERDF/EU'', by grant CEX2025-001574-S ``Centro de Excelencia Severo Ochoa'' funded by MICIU/\allowbreak AEI/\allowbreak 10.13039/\allowbreak 501100011033, and by HADRON-2030 funded by the European Union's Horizon Europe research and innovation programme under Grant Agreement No.~101292522. It was also supported in part by the DFG through the research unit FOR~5327 (Project No.~458854507) and the Cluster of Excellence PRISMA$^{++}$ (EXC~2118/1, Project No.~390831469), by MICINN under grant PID2023-146142NB-I00, and through the Severo Ochoa Centres of Excellence Programme 2025--2029 (CEX2024-001441-S). IFAE is partially funded by the CERCA program of the Generalitat de Catalunya.

\bibliographystyle{QCDEX2026}
\bibliography{QCDEX2026_Rivera}

\end{document}